\documentclass[11pt]{m2piart}
\usepackage{graphicx,amsmath,amssymb}
\usepackage[margin=1.5in]{geometry}
\usepackage{array,booktabs,tabularx,tikz}
\usepackage[section]{placeins}
\usepackage[hidelinks]{hyperref}
\providecommand{\appendixname}{Appendix}
\numberwithin{equation}{section}
\hypersetup{pdftitle={Information Compartmentalization and Decision-Process Modeling in a Multi-Agent Organizational Simulation},pdfauthor={Mehdi Bozzo-Rey, Samprit Ghosh, Tymofii Kargin, Prangya Parida, Reza Sadoughian, Mei Xiao}}

\begin{document}
\newcommand{\namedauthor}[4]{%
  \author{\NoCaseChange{\hyperlink{#3}{\MakeUppercase{#1}}}}%
  \expandafter\def\csname authorinfo#3\endcsname{%
    \begin{tabular}[t]{@{}l@{}}
      \raisebox{1.3\baselineskip}[0pt][0pt]{\hypertarget{#3}{}}%
      \textbf{#1}\label{author-#3}\\
      \textit{#4}\\
      \href{mailto:#2}{\texttt{#2}}\\
      ORCID~\href{https://orcid.org/#3}{\texttt{#3}}
    \end{tabular}}}
\newcommand{\authorinfo}[1]{\csname authorinfo#1\endcsname}

\title[Compartmentalization \& decision processes]{Information Compartmentalization and Decision-Process Modeling in a Multi-Agent Organizational Simulation}

\namedauthor{Mehdi Bozzo-Rey}{mehdi@qap-partners.com}{0000-0002-0721-0735}{Quantum Advantage Partners}
\namedauthor{Samprit Ghosh}{samprit.ghosh@ucalgary.ca}{0009-0009-0863-663X}{University of Calgary}
\namedauthor{Tymofii Kargin}{t.kargin@uleth.ca}{0009-0001-0313-8406}{University of Lethbridge}
\namedauthor{Prangya Parida}{ppari017@uottawa.ca}{0009-0008-7248-3976}{University of Ottawa}
\namedauthor{Reza Sadoughian}{reza.sadoughian@gmail.com}{0000-0001-7508-8754}{Independent Researcher}
\namedauthor{Mei Xiao}{mxu394@uregina.ca}{0009-0002-3488-1291}{University of Regina}

\thanks{This work was produced in the PIMS Math to Power Industry (M2PI) program. The problem was proposed by Quantum Advantage Partners (QAP) as the project's industry partner; M.~Bozzo-Rey is affiliated with QAP. Authors are listed alphabetically by surname. Correspondence to \mbox{M.~Bozzo-Rey}. \protect\hyperlink{0000-0002-0721-0735}{For affiliations, email addresses and ORCID iDs, see p.~\protect\pageref*{author-0000-0002-0721-0735}}}

\begin{abstract}
We simulate a team deciding which business opportunities to pursue.
With full information the five roles use either uniform weights (A) or
role-specific weights (B). In C, specialists receive noisy estimates of
hidden attributes and may request information. Our correction lowers
mean gross margin at positive competition levels and reverses its slope.
With capped linear scoring at the default cutoff, A earns the most net
revenue and pursues more deals. Who may request information at a tie
can reverse the B and C ranking. After initial mismatches a source-informed
simulator reproduces nine original and composite means at the available
precision. Its factorial analysis shows that the margin change alone
lowers revenue while both composite revisions raise it. In one revision
no pairwise difference meets the adjusted threshold. In the other the
largest detected gap is about 0.11\% of mean revenue. With twenty attributes,
C has the highest mean discounted net profit under both margin laws.
Under decreasing margins, the 95\% confidence interval for C's mean profit
includes zero. Several rules change together. These results do not establish a
general advantage for restricting access.
\end{abstract}
\def\shortauthors{Bozzo-Rey, Ghosh, Kargin, Parida, Sadoughian, Xiao}

\maketitle

\section{Introduction}
\label{sec:intro}

Consider a company in which, by default, every executive sees everything about every deal.
The chief executive, the finance lead, the technologist, and the heads of sales and operations all read the same complete dossier, weigh it the same way, and vote.
We take full shared information and uniform scoring as this model's baseline, then ask how the comparison changes when roles use distinct weights and have different access to deal attributes.
Does explicitly modelling what each role does \emph{not} see, and how each role weighs what it does see, produce measurably better collective decisions than the shared-context default?

Five executives vote on deals each quarter. We measure cumulative
net revenue $\Pi$ over five years, subtracting the costs of all pursuits
from receipts on wins. Moving from A to B changes how each role
scores the same information. Moving from B to C jointly changes
visibility, observation noise and communication.

\begin{center}
\small
\begin{tabular}{@{}>{\raggedright\arraybackslash}p{0.26\textwidth}>{\raggedright\arraybackslash}p{0.32\textwidth}>{\raggedright\arraybackslash}p{0.32\textwidth}@{}}
\hline
\textbf{Configuration} & \textbf{What each role knows} & \textbf{How each role decides} \\
\hline
A: shared baseline & every role sees every deal attribute & every role uses the same scoring rule \\
B: role-specialized & every role sees every deal attribute & each role uses its own scoring weights \\
C: compartmentalized & each role sees some attributes directly, and estimates or requests the rest & each role uses its own weights, with limited communication \\
\hline
\end{tabular}
\end{center}

Our initial hypothesis was that dividing the work among specialists would improve decisions.
At the default cutoff A leads in the original model at all three seeds examined
and after the margin correction at seed 42. We test how sensitive this
ranking is to the scoring and request rules.
Classical team theory formalizes a common-payoff decision through component decision functions based on the information available to each team member~\cite{radner1962team}.
Hong and Page assume intelligent solvers, a difficult task, a diverse population and a unique best solver. Under independent sampling with full support, almost surely there are group and pool sizes for which a random group outperforms the same number of top individual solvers from the larger pool~\cite{hong2004groups}.
Neither result predicts how our voting rule, request protocol or channel reliability affects revenue.
We ask which changes in the model alter the ranking and how precisely we can estimate the differences.

\subsection{Contributions}
This paper presents a computational case study of a business-development team simulation that combines role-specific utility, partial and noisy observations, decision aggregation, and constrained communication.
In COM-MTDP, agents update their beliefs after local observations and again after receiving messages~\cite{pynadath2002communicative}.
In CAST, agents use a shared mental model to anticipate what information teammates need and send it proactively~\cite{yen2006cast}.
Here a role requests a missing attribute when the vote permits it. We claim no architectural priority.
On that basis the paper makes three contributions.
First, we subject the model's own specification to a structured review and identify a defect in the direction in which gross margin responds to competition.
We compare that correction in isolation with two implementations that also change the decision or outcome rules (Sections~\ref{sec:model} and~\ref{sec:results}).
Second, we use paired Monte Carlo comparisons, adjust for multiple testing and compare decisions with a benchmark. Table~\ref{tab:reproducibility-status} identifies how each experiment was checked.
Third, we vary channel reliability, profit accounting and decision thresholds.
We also examine a second opinion in a separate classification task.
The factorial analysis in Section~\ref{sec:results-decomposition} estimates the effects of individual rules within the simulator.
Appendix~\ref{app:register} identifies discrepancies between the written model and its implementation.

\subsection{Report outline}
Sections~\ref{sec:model}--\ref{sec:results} present the models, methods and results.
Section~\ref{app:transfer} proposes tests of transfer. The \hyperref[app:transfer-evidence]{supplement} specifies six tests on new data.
Section~\ref{sec:conclusion} summarizes the implications and open questions.

\section{Mathematical models}\label{sec:model}
Quantum Advantage Partners proposed the project. Its brief
(\texttt{0cffefc}, \texttt{docs/\allowbreak{}technical\_brief.md}) specifies a market,
five executive roles and three configurations. We first describe the
six-attribute reference with only the margin distribution corrected.
It preserves the decision and outcome rules of the frozen implementation
(\texttt{ffed591}). We use the original law as a comparator and
describe the two broader revisions separately. The defaults are
simulation assumptions. No firm-level data were used to estimate the
role weights.
\subsection{The reference with decreasing expected margin}
\label{sec:model-official}

\paragraph{Market and deals}
A company evaluates deals over $T=20$ quarters in a stochastic market.
The market state $s_t\in[0,1]^3$ collects aggregate demand, competitive
intensity, and technological disruption, and evolves as a clipped vector
autoregression
\[
  s_t=\operatorname{clip}_{[0,1]^3}
  \bigl(\mu+A(s_{t-1}-\mu)+\varepsilon_t\bigr),
  \qquad \varepsilon_t\sim\mathcal{N}(0,\Sigma),
\]
where $\mu$ is the centre of the unclipped transition, $A$ is the diagonal persistence matrix,
and $\Sigma$ is the innovation covariance matrix. We clip each component to $[0,1]$. Values below zero become zero and values above one become one.

Starting at $s_0=\mu$, we update the state before arrivals. Each quarter, $D_t\sim\mathrm{Poisson}(\lambda_0+\lambda_1s_t^{(1)})$
deals arrive. Each deal $j$ is characterized by a six-dimensional attribute
vector $x_j=(x_{j,1},\ldots,x_{j,6})$, with distributions summarized in
Table~\ref{tab:attributes}. Gross margin, the share of revenue left after direct costs, enters the deal score. Higher demand increases expected revenue,
higher technological disruption increases expected complexity, and higher
competition decreases expected gross margins.

\begin{table}[ht]
\centering\small
\begin{tabular}{llll}
\hline
Attribute & Symbol & Distribution & Conditioned on \\
\hline
Revenue potential & $x_1$ & $\mathrm{LogNormal}(\mu_r(s_t),\sigma_r)$ & demand \\
Technical complexity & $x_2$ & $\mathrm{Beta}(\alpha_c,\beta_c(s_t))$ & tech disruption \\
Gross margin & $x_3$ & $\mathrm{Beta}(2,5+2s_t^{(2)})$ & competition \\
Strategic fit & $x_4$ & $\mathrm{Uniform}(0,1)$ & --- \\
Resource requirement & $x_5$ & $\mathrm{Gamma}(k,\theta(x_2))$ & complexity \\
Time to close & $x_6$ & $1+\mathrm{Poisson}(\mu_{tc})$ & --- \\
\hline
\end{tabular}
\caption{Deal attributes and their market-conditioned distributions in
 the principal model. The gamma parameters are shape $k$ and scale $\theta$.}
\label{tab:attributes}
\end{table}

The conditional expectation of gross margin is
\[
  \mathbb{E}[x_3\mid s_t^{(2)}]=\frac{2}{7+2s_t^{(2)}},
  \qquad
  \frac{\partial}{\partial s_t^{(2)}}
  \mathbb{E}[x_3\mid s_t^{(2)}]
  =-\frac{4}{(7+2s_t^{(2)})^2}<0.
\]
Thus the margin distribution reflects the assumption that competition
compresses expected gross margins. The default calibration is given in
Appendix~\ref{app:params}.

\paragraph{Roles and visibility}
The organization consists of five decision-making agents, the CEO, CFO, CTO,
VP~Sales, and VP~Operations. Each role has a visibility set
$V_i\subseteq\{1,\ldots,6\}$ (Table~\ref{tab:visibility}). In the
compartmentalized configuration, an agent observes the true values of its
visible attributes and receives noisy estimates of the remaining attributes.
Before any communication, the corresponding observation model is
\[
  \tilde{x}_{j,k}^{(i)}=
  \begin{cases}
    x_{j,k}, & k\in V_i,\\
    x_{j,k}+\eta_{j,k}^{(i)}, & k\notin V_i,
  \end{cases}
  \qquad
  \eta_{j,k}^{(i)}\sim\mathcal{N}(0,\sigma_{\text{noise}}^2),
\]
where the noisy expression denotes the estimate before any domain-specific
numerical safeguards. In the full-information configurations, all six
attributes are observed without noise.
\begin{table}[ht]
\centering\small
\begin{tabular}{ll}
\hline
Role & Visible attributes \\
\hline
CEO & $x_1,x_4$ \\
CFO & $x_1,x_3,x_5$ \\
CTO & $x_2,x_4$ \\
VP~Sales & $x_1,x_6$ \\
VP~Ops & $x_2,x_5$ \\
\hline
\end{tabular}
\caption{Direct visibility sets in the six-attribute framework.
 Outside its set, a role receives a noisy estimate in Configuration~C,
 whereas all attributes are directly observed in Configurations~A and~B.}
\label{tab:visibility}
\end{table}

\paragraph{Decisions and aggregation}
Agent $i$ scores deal $j$ with a weighted utility
\begin{equation}
  u_i(j)=\sum_{k=1}^{6}w_{i,k}\,g_k\bigl(\tilde{x}_{j,k}^{(i)}\bigr),
  \qquad w_{i,k}\geq0,\quad \sum_{k=1}^{6}w_{i,k}=1.
  \label{eq:utility}
\end{equation}
For an observed vector $x$ the reference score uses
\[
g(x)=\big(\min(x_1/50,1),1-x_2,x_3,x_4,1-\min(x_5/10,1),1-\min(x_6/6,1)\big).
\]
The code applies no further domain clipping to noisy estimates.
The score is a decision rule. It need not lie in $[0,1]$ for noisy
inputs. Each role sees 60--85\% of its utility weight directly.
Before saturation, raw noise of 0.3 gives score standard deviations of
$(.006,.3,.3,.3,.03,.05)$ in attribute order. Request priority
follows weights, even when another attribute adds more uncertainty.
In A all roles see the true values and use the same uniform
weights, so their votes coincide. B keeps complete information and uses
role weights. C uses B's weights with the visibility restrictions above.
\begin{table}[ht]
\centering\small
\setlength{\tabcolsep}{4pt}
\begin{tabular}{lcccccc}
\hline
Role & $w_1$ (rev) & $w_2$ (cplx) & $w_3$ (margin) & $w_4$ (fit)
     & $w_5$ (res) & $w_6$ (time) \\
\hline
CEO      & 0.25 & 0.05 & 0.15 & 0.35 & 0.10 & 0.10 \\
CFO      & 0.20 & 0.05 & 0.35 & 0.05 & 0.30 & 0.05 \\
CTO      & 0.10 & 0.35 & 0.05 & 0.30 & 0.15 & 0.05 \\
VP~Sales & 0.35 & 0.05 & 0.10 & 0.10 & 0.05 & 0.35 \\
VP~Ops   & 0.10 & 0.25 & 0.10 & 0.05 & 0.40 & 0.10 \\
\hline
\end{tabular}
\caption{Role-specific utility weights for Configurations~B and~C in the
 six-attribute framework. Configuration~A uses the uniform vector
 $w_{i,k}=1/6$.}
\label{tab:weights}
\end{table}

Each agent votes to pursue the deal when its utility exceeds the decision
threshold $\theta_i$ (default $\theta_i=0.5$). Writing
$\mathbf{1}\{\cdot\}$ for an indicator, the individual vote and aggregate
voting score are
\[
  v_i(j)=\mathbf{1}\{u_i(j)>\theta_i\},
  \qquad S_j=\sum_{i=1}^{5}\alpha_i v_i(j),
\]
where
\[
  \alpha=(0.30,0.20,0.15,0.20,0.15)
\]
in CEO, CFO, CTO, Sales and Operations order. These governance weights
aggregate votes and differ from the attribute weights $w_{i,k}$.
The weights in the QAP brief
(\S6.1) represent an illustrative hierarchy. The CEO has the largest
vote but cannot act alone. Finance and Sales have equal influence over
resource commitments for prospective revenue. Either reaches 0.50
with the CEO, compared with 0.45 for Technology or Operations with the CEO.

The brief requires $S_j>0.5$ and specifies a CEO casting vote only
for C after the request rounds (\S6.2). The market implementations
apply the same final rule to A, B and C. If $|S_j-0.5|<10^{-9}$,
the CEO's vote settles the deadlock without an extra round or random
draw. Otherwise pursuit requires $S_j>0.5$. This fixes the final tally rule alone. A cannot tie because its votes coincide.
If the CEO and only the CFO or Sales vote yes at the \emph{final}
tally, they prevail against three no votes. In C a request may first
change that profile.

\paragraph{Requests in C}
The brief (\S6.2) allows minority requests without a majority but
does not identify a minority at a tie. The implementations differ.
Before each of at most three rounds the reference stops if
$|S_j-0.5|>\max(\delta,10^{-9})$, with $\delta=0.15$.
Roles opposing the provisional decision $\mathbf{1}\{S_j>0.5\}$
can request their highest-weight hidden attribute. The role receives
the true value, updates the observation and votes again. At equality,
yes voters can request information before the final tie-break.
Equal weights on hidden attributes favour the lowest index.

Away from a tie, only voters on the lower-weight side may revise
their votes. A switch therefore strengthens the current majority,
and the same reasoning applies in later rounds. At a tie, only yes
voters may switch in the reference. Relative to the initial decision
with the CEO tie-break, a reversal can thus only turn pursuit into
decline. Only two of the 32 possible profiles permit this, namely the
CEO voting yes with just the CFO or just Sales. This counts possible
profiles without assigning probabilities to them.

\paragraph{Information omitted from C}
The brief (\S\S4.2 and 4.4) gives the CEO the batch means of revenue
potential and resource demand and the full market state. Sales receives
a demand signal. The six-attribute score in the brief supplies no rule
for using these inputs. The reference and Composite~I omit them.
Composite~II stores them without using them in the score. Competition
affects both the margin distribution and the win probability, so a rule
using that information could shift a score across its cutoff.

With the other four final votes fixed, changing the CEO vote moves
$S_j$ by 0.30. It changes the outcome exactly when the other yes votes
weigh between 0.20 and 0.50 inclusive, in 10 of their 16 possible
profiles. This count assigns no probabilities. A different pursuit set
can change resource allocation and raise or lower revenue. The B--C
contrast does not estimate either signal's effect.

\paragraph{Resources, wins and net revenue}
In quarter $t$ let $\mathcal P_t$ contain the pursued deals and
$D_t^P=\sum_{\ell\in\mathcal P_t}x_{\ell,5}$.
For $D_t^P>0$ allocate $r_j=10x_{j,5}/D_t^P$ to each pursued deal.
Otherwise set $r_j=0$. Using true attributes, with the deal index
suppressed on $x$, the win probability is $p_j=(1+\exp(-z_j))^{-1}$,
where
\[
\begin{aligned}
z_j={}&-1+0.8\min(x_1/50,1)-0.5x_2+0.3x_3+0.4x_4\\
&-0.6s_t^{(2)}+\min\{r_j/\max(x_5,0.01),2\}.
\end{aligned}
\]
Let $Y_j$ indicate a win and $\xi_j\sim\mathcal N(0,0.1^2)$ the
multiplicative revenue shock. With engagement cost $c_0=1$ the payoff is
\begin{equation}\label{eq:pi}
\Pi=\sum_{t=1}^T\sum_{j\in\mathcal P_t}
\left[Y_j\max\{0,x_{j,1}(1+\xi_j)\}-0.1r_j-c_0\right].
\end{equation}
Every pursuit incurs both costs, including losses. With positive
pursued demand the resource charge totals one unit per active quarter.
More pursuits redistribute the budget and can alter win probabilities.
Requests carry no direct monetary charge.

\subsection{Which rules change across implementations?}\label{sec:model-review}
\paragraph{Frozen comparator}\phantomsection\label{sec:model-frozen}
Writing $s=s_t^{(2)}$, the original law $\mathrm{Beta}(2+2s,5)$
has mean $(2+2s)/(7+2s)$. As competition rises from 0 to 1, this mean
rises from $2/7$ to $4/9$, contrary to the brief's stated direction.
The frozen code follows the numerical default in the brief itself.
Our replacement is one way to meet that requirement. Its mean falls
from $2/7$ to $2/9$ and is lower at every $s>0$ (0.250 versus 0.375 at
$s=0.5$). Both level and slope change. Table~\ref{tab:register}
records the remaining implementation choices.

\begin{table}[htbp]
\centering\small
\setlength{\tabcolsep}{3pt}
\begin{tabular}{@{}llllll@{}}
\toprule
Version & Margin & Revenue score & Win rule and costs & Band & Ask at tie\\
\midrule
Correction only & Falling & Capped linear & Reference & .15 & Yes voters\\
Frozen & Rising & Capped linear & Reference & .15 & Yes voters\\
Composite I & Falling & Capped log & Reference & .15 & Yes voters\\
Composite II & Falling & Unscaled log & Raw, no cap or fee & 0 & Both sides\\
12 attributes & Rising & Capped linear & New logit, same costs & .15 & Yes voters\\
20 attributes & Rising & Capped linear & New logit and costs & .15 & Yes voters\\
\bottomrule
\end{tabular}
\caption{Market defaults. Margin refers to its mean as competition rises.
In C, requesters need a hidden attribute and a round left. The CEO settles
final ties. Both extensions change attribute weights, omit the extra CEO and
Sales inputs and have falling-margin sensitivity runs. Only the
20-attribute model excludes hidden values from scoring and discounts receipts.}
\label{tab:source-states}\label{tab:configs}
\end{table}
\paragraph{Composite I}
For the implementation at \texttt{9566497}, write $h(z)=\min(1,\max(0,z))$.
The implementation is documented in \texttt{Mei/\allowbreak{}docs/\allowbreak{}TECHNICAL\_UPDATE.md}.
A role observing $x$ scores it with
\[
\begin{aligned}
 g^{\rm I}_1(x_1)&=\min\left\{1,\frac{\log(1+\max(0,x_1))}{\log 51}\right\},\\
 (g^{\rm I}_2,\ldots,g^{\rm I}_6)&=
 (1-h(x_2),h(x_3),h(x_4),1-h(x_5/10),1-h(x_6/6)).
\end{aligned}
\]
Compared with the frozen code, this variant changes the margin law (F1),
the form of the revenue score (F2) and the treatment of out-of-domain
observations (F7). The last two changes distinguish it from the
margin-only correction. The win model, engagement fee and voting
weights remain those of the reference. A and B observe the true attributes.
In C a hidden attribute first receives Gaussian observation noise
($\sigma=0.3$). The noise is additive on the raw scale. A successful request replaces that observation with the
true value. Neither the CEO's batch summaries nor the Sales demand
signal enters this implementation.

For C the code tests $|S-0.5|\leq 0.15$ before each of at most three
rounds. A voter opposing the provisional outcome
$\mathbf 1\{S>0.5\}$ requests its highest-weight remaining hidden
attribute if one is available. At equality the provisional outcome
is rejection and the yes voters may request information. The CEO
resolves a tie in the final tally. Of the 32 possible vote profiles, 18
lie in the closed band in exact arithmetic. With the archived summation
order we counted 10 on CPython 3.12.5 and 11 on 3.9.6 because of
floating-point comparisons at the endpoints. The frozen run records
Python 3.12.5 and the factorial audit 3.12.8. The original Composite~I
runtime is unknown. Counts describe eligibility, not request frequencies. A zero band admits four tied profiles with the default weights.
With equal weights it admits none, whereas the 0.15 band admits 20.
\paragraph{Composite II}\phantomsection\label{sec:model-alternative}
The code at \texttt{e0711a8} has an unbounded revenue score,
$\log(1+\max(x_1,-0.999999))$.
The other five components retain the reference transformations.
In the win logit, replace $\min(x_1/50,1)$ with $x_1$ and remove the
upper cap on resource adequacy. Set $c_0=0$ in Equation~\eqref{eq:pi}.
The CEO and Sales context fields are stored but do not enter scoring.

The code compares $S_j$ directly with $0.5\pm\max(\delta,10^{-9})$.
At the default $\delta=0$ the attainable profiles in the band are ties.
At an exact tie each role may request its highest-weight hidden attribute. In a
wider band with unequal tallies only voters on the lower-weight side
may ask. An equal-weight panel of five cannot tie, although a band
of 0.15 admits tallies of 0.4 and 0.6. The baseline returns exact values. When the unreliable
channel is enabled, missing replies leave the observation unchanged.
Delivered values receive Gaussian noise (standard deviation 0.1) and
domain clipping. Replies flagged as distorted also include a directional
shift $a_i q_k b_k$ before clipping. The first role with direct access in the stated order supplies the
reply. Here $a_i$ is its intent, $q=(1,-1,1,1,-1,-1)$ and $b=(5,.25,.25,.25,2,1)$.
The three unreliable settings in Table~\ref{tab:reliability} use $a=(0,-1,0,1,-1)$ in the role order
above. Flags from neutral senders imply no shift. Missing and flagged
replies are mutually exclusive outcomes of a single draw.
The channel consumes additional random draws, so shared market paths
need not imply identical subsequent observation noise.
\subsection{A twenty-attribute discounted net-profit variant}
In the six-attribute model margin affects the probability of winning,
and time to close affects the decision score. Neither directly changes
receipts conditional on winning a given deal. This variant applies margin
to receipts, discounts them to account for time to close and changes
the win model and costs.
The original attributes $x_1,\ldots,x_6$ are retained.
The variant adds acquisition cost ($x_7$), contract duration ($x_8$), customer credit risk ($x_9$), implementation risk ($x_{10}$), regulatory burden ($x_{11}$), security sensitivity ($x_{12}$), and integration difficulty ($x_{13}$).
Further attributes are expansion potential ($x_{14}$), competitive pressure ($x_{15}$), reference value ($x_{16}$), delivery capacity fit ($x_{17}$), requirements clarity ($x_{18}$), partner dependency ($x_{19}$), and legal/procurement friction ($x_{20}$).
The submitted baseline uses the increasing-margin law of
Section~\ref{sec:model-review}. The sensitivity run substitutes the
decreasing law, with $s=s_t^{(2)}$.

Allocate $r_j$ as in the reference, splitting 10 units in proportion
to demand among pursued deals. Put $h_j=\min\{r_j/\max(x_5,0.01),2\}$
and $q_j=\min(x_1/50,1)$. Suppressing the deal index on the attributes,
the win logit at the baseline calibration is
\[
\begin{aligned}
 z_j={}&-0.8+0.7q_j-0.4x_2+0.25x_3+0.35x_4-0.5s+0.9h_j\\
 &-0.5x_{10}-0.35x_{13}+0.35x_{18}-0.45x_{15}-0.2x_{12}\\
 &-0.2x_{11}-0.25x_{19}-0.3x_{20}+0.4x_{17}.
\end{aligned}
\]

A won deal books the pre-cost value
\[
V_j =
\frac{
\max\left\{x_{j,1}x_{j,3}U_jL_j(1+\epsilon_j),\,0\right\}
}{(1+\rho)^{x_{j,6}}},
\qquad
\epsilon_j \sim \mathcal{N}(0,\sigma_{\mathrm{rev}}^2),
\]
with upside multiplier and credit haircut
\[
\begin{aligned}
U_j &={} 1
+ \lambda_{\mathrm{dur}}\min\{x_{j,8}/s_{\mathrm{dur}},1\}
+ \lambda_{\mathrm{exp}}x_{j,14}
+ \lambda_{\mathrm{ref}}x_{j,16},\\
L_j &={} \max\{1-\lambda_{\mathrm{cred}}x_{j,9},0\}.
\end{aligned}
\]
Every pursued deal incurs
\[
\begin{aligned}
C^{\mathrm{base}}_j ={}&
\kappa_0
+ \kappa_r r_j
+ \kappa_a x_{j,7}
+ \kappa_c x_{j,2}x_{j,5} \\
&+ \kappa_d x_{j,5}(x_{j,10}+x_{j,13}+x_{j,19})
+ \kappa_g(x_{j,11}+x_{j,12}+x_{j,20}),
\end{aligned}
\]
and a lost pursuit incurs the additional penalty $C^{\mathrm{fail}}_j=\kappa_f+\kappa_{fr}r_j$.
With pursue indicator $a_{tj}$ and win indicator $Y_{tj}$, cumulative discounted net profit is
\[
\Pi =
\sum_{t=1}^{T}\sum_{j=1}^{D_t} a_{tj}
\left[
Y_{tj}V_{tj}
- C^{\mathrm{base}}_{tj}
- (1-Y_{tj})C^{\mathrm{fail}}_{tj}
\right].
\]
The quarterly discount rate is 0.03, $s_{\rm dur}=8$ and
$\sigma_{\rm rev}=0.1$. In equation order the three upside coefficients
are $(0.60,0.60,0.35)$ and the credit coefficient is 0.15. The six base
cost coefficients are $(1,0.1,0.15,0.5,0.1,0.1)$ and the two failure
coefficients are $(1,0.05)$.
Only receipts are discounted, from closing to pursuit. Neither
costs nor quarter $t$ net values are discounted to the start of the
simulation. Resources do not carry over.

Configurations~A and~B observe all attributes exactly.
In C, each role initially observes only its visibility set exactly. Hidden attributes are unavailable until requested, and no CEO aggregate summaries are supplied.
The visibility sets are listed as attribute indices below.
\begin{center}
\small
\setlength{\tabcolsep}{4pt}
\begin{tabular}{@{}ll@{\qquad}ll@{}}
\hline
Role & $V_i$ & Role & $V_i$ \\
\hline
CEO & $\{1,4,8,11,14,15,16\}$ & CFO & $\{1,3,5,7,8,9,15,20\}$ \\
CTO & $\{2,4,10,11,12,13,18,19\}$ & VP~Sales & $\{1,6,7,8,14,15,16,18,20\}$ \\
VP~Ops & $\{2,5,10,11,12,13,17,18,19\}$ & & \\
\hline
\end{tabular}
\end{center}
A uses uniform weights $w_{i,k}=1/20$. B and C use role-specific twenty-entry vectors.
Each role renormalizes its weights over the currently available attribute indices $\mathcal I_i(j)$:
\[
u_i(j)=
\frac{\displaystyle\sum_{k\in\mathcal I_i(j)}
w_{i,k}\,g_k\!\left(\tilde{x}_{j,k}^{(i)}\right)}
{\displaystyle\sum_{k\in\mathcal I_i(j)}w_{i,k}}.
\]
Let $b_k$ be the observed value divided by its scale and clipped to $[0,1]$.
Use $g_k=1-b_k$ for $k\in\{2,5,6,7,9,\ldots,13,15,19,20\}$ and $g_k=b_k$ otherwise.
The scales for $k=1,5,6,7,8$ are $50,10,6,8,8$. All others are one.
In C, a received attribute expands $\mathcal I_i(j)$ and its noisy value enters the recomputed score. In A and B, all twenty attributes are available.
Roles vote to pursue when $u_i(j)>0.5$.

Use the reference voting weights, CEO tie-break, three-round limit
and distance test at $\delta=0.15$ (10 of 32 profiles on CPython 3.12.5).
Voters opposing $\mathbf 1\{S_j>0.5\}$, hence yes voters at equality,
request their highest-weight unavailable attribute. Replies are
$x_k+\eta_k$, $\eta_k\sim\mathcal N(0,0.3^2)$. Recipients vote again.
Requests have no monetary charge.

\section{Methods}\label{sec:methods}
\subsection{Paired market histories}\label{sec:methods-crn}
For each market experiment we compare configurations within the same
simulated history. Unless otherwise stated we use $M=500$ independent
histories of $T=20$ quarters and seed 42. Within each of the six-, twelve-
and twenty-attribute experiments, A, B and C share the market path,
deals, win draws and revenue shocks for each history. Each configuration
has its own random stream for noise in observations or replies.
For outcomes $X_r,Y_r$ the sampling
unit is a history and the contrast is $D_r=Y_r-X_r$. Since
\[
 {\rm Var}(D_r)={\rm Var}(Y_r)+{\rm Var}(X_r)-2{\rm Cov}(Y_r,X_r),
\]
positive covariance improves precision relative to independent runs.
Comparisons across margin laws are separate sensitivity checks.
Changing beta parameters can change subsequent random draws even when
the seed is held fixed.
\subsection{Statistical protocol}\label{sec:methods-stats}
Within each market specification we estimate a contrast by the mean
$\bar D$ of the history-level differences. With sample standard
deviation $s_D$, the nominal 95\% interval is
$\bar D\pm t_{0.975,M-1}s_D/\sqrt M$ and the standardized paired
effect is $d_z=\bar D/s_D$ for $s_D>0$. For each primary three-way
comparison we test $B-A$, $C-A$ and $C-B$ using two-sided paired
$t$ tests at $0.05/3$ per contrast. Where available we also report
two-sided Wilcoxon signed-rank tests. This correction applies within
a specification. We give the factorial analyses their own families and
report nominal intervals for the threshold and margin sensitivities
and the second opinion. We adjust separately for four post hoc clipping contrasts. No equivalence margin was specified.
\subsection{Evaluation criteria}\label{sec:methods-lenses}
\paragraph{Twelve-attribute benchmark}
The original experiment at \texttt{89d11dda9198} uses increasing
expected margins and a default individual utility cutoff of 0.40.
The collective vote threshold stays at 0.50, with final ties decided
by the CEO. The win logit uses the six core features plus cash-flow timing,
payment risk, integration risk, compliance risk, capacity fit and
renewal potential, all transformed. C adds Gaussian noise (standard
deviation 0.3) to hidden attributes and receives exact replies. Configuration O knows the true attributes and market state. It selects a subset $S$ of
the quarter's candidates $J_t$ using an expected-payoff criterion.
For positive demands $d_j$ and budget $b$, the allocation and objective are
\[
 a_j(S)=\frac{b d_j}{\sum_{\ell\in S}d_\ell},\qquad
 F_t(S)=\sum_{j\in S}\big[p_j(S)R_j-c a_j(S)-e\big],
 \qquad F_t(\varnothing)=0.
\]
Here $p_j(S)$ is the win probability, $R_j$ the unperturbed revenue
potential, $c$ the unit resource cost and $e$ the engagement fee.
O enumerates all subsets for $|J_t|\leq18$. Otherwise it selects the
deals with $F_t(\{j\})>0$, a heuristic whose use frequency was not
recorded. Only exhaustive enumeration guarantees maximization of this
criterion. Wins and realized revenues remain random. Realized regret
$\Pi_O^{(r)}-\Pi_k^{(r)}$ can therefore be negative. Even where enumeration is exact, it
chooses a centralized pursuit set. Optimizing decentralized rules can be
NP-hard even for two decision makers with binary actions in finite
team problems~\cite{tsitsiklis1985complexity}. That result does not
classify the computational complexity of our simulator.

For a configuration $k$ let $y_{k,i}=1$ denote pursuit of candidate
$i$ and 0 rejection. With $N>0$ decisions pooled across histories, set
\[
 q_{ab,k}=N^{-1}\sum_{i=1}^N
 \mathbf{1}\{y_{O,i}=a,\ y_{k,i}=b\}.
\]
Agreement is $q_{00,k}+q_{11,k}$. False pursuits $q_{01,k}$ and
false rejections $q_{10,k}$ both use all decisions as their denominator.
These measures compare policies with O, whose choices need not
maximize realized revenue.
\paragraph{Diagnostics for a binary decision}
In a separate classification task, a world's score $z$ sums 24 signed
fact signals weighted by importance and domain. Its label is $y=\mathbf 1\{z\geq0\}$.
In A and B all roles have access to all facts, with common processing
in A and specialized processing in B. Observations are noisy.
Only C and D start with role-specific subsets and communicate.
Each role can seek up to two priority facts per round for three
rounds, subject to link capacity and responder access, with no vote trigger.
A role adds to its bias a weighted sum of signed beliefs $2p-1$
over known facts, where $p$ denotes its probability assessment
and the weights combine importance and the role's domain weights.
The sign of the mean of four role scores determines the initial decision,
with zero favouring approval. D adds a reviewer.
Let $u$ indicate
unanimity of the first-pass recommendations, $b$ their collective
decision before review, $a$ the final decision and $q$ final confidence.
For the $n$ first-pass roles, let $K_i$ contain the facts known to
role $i$ after communication, and $H$ the facts at or above the
world's 75th percentile of importance. We average three quantities
over trials,
\[
 F=u\,\mathbf 1\{b\ne y\},\qquad
 E=q-\mathbf 1\{a=y\},\qquad
 L=\frac{1}{n}\sum_{i=1}^n |H\setminus K_i|.
\]
False consensus $F$ concerns the pre-review decision. The signed error
$E$ can average to zero even with poor calibration. $L$ counts missing
important facts per role. It differs from both the number missing
from the group as a whole and the fraction of unanswered requests in
the revenue experiment.
\subsection{Reproducibility and limits}\label{sec:methods-verification}
Bozzo-Rey's audit used a separate simulator for the six-attribute model.
The AI-assisted implementation used written factor definitions,
known target means and source inspection, without importing
contributors' simulation modules. After five- and six-factor
comparisons missed Xiao's results, source inspection identified
clipping of noisy inputs. The revised simulator matched all nine mean cumulative net
revenues for A, B and C across the frozen reference and Composites I
and II at the precision available (Table~\ref{tab:reproducibility-status}).
This was a source-informed check. It cannot establish that the written
equations alone suffice, that individual decisions agree, or that the
model and its causal interpretation are valid. Its scope excluded
the channel sweeps, extended models and second-opinion experiment.

\begin{table}[htbp]
\centering\footnotesize
\setlength{\tabcolsep}{3pt}
\renewcommand{\arraystretch}{1.04}
\begin{tabular}{@{}>{\raggedright\arraybackslash}p{.19\linewidth}%
>{\raggedright\arraybackslash}p{.215\linewidth}%
>{\raggedright\arraybackslash}p{.345\linewidth}%
>{\raggedright\arraybackslash}p{.184\linewidth}@{}}
\toprule
Result & Verification & Agreement or limitation & Code or record\\
\midrule
Frozen reference & Original code vs.\ separate simulator &
All three unrounded means match. Maximum absolute error over 1,500 outcomes
was $5.68\times10^{-14}$. Only summaries were checked for the other seeds. & \texttt{ffed591}\newline Audit G, M0\\
Margin change only & Modified reference vs.\ factorial cell &
Maximum absolute difference over 1,500 outcomes was $5.68\times10^{-14}$. &
\texttt{ffed591}\newline Audit S, M1\\
Composite I (Xiao) & Separate simulator vs.\ source table &
Three means agree to three decimals. Original driver and unrounded outputs unavailable. & \texttt{9566497}\newline Audit G\\
Composite II (Parida) & Separate simulator vs.\ stored output &
Maximum absolute difference across three unrounded means was zero.
No comparison of individual histories. & \texttt{e0711a8}\newline Audit G\\
Seven and eight factors & Effect checks on stored outputs &
128 and 256 settings share code. All six F4a and F4b estimates
match a second calculation on the same data. & Audit S, E\\
Channel tests (Parida) & Original code rerun for 20 scenarios &
Largest reported difference across summary fields was
$2.27\times10^{-13}$. Extra sweeps have summary evidence only. &
\texttt{831f3ee}\newline Audit P\\
Discounted profit (Ghosh) & Original driver, 200 and 500 histories &
500-history means match to three decimals. At 200, C rounds to 76.8, not the reported 76.9. & \texttt{2560291}\newline Audit G20, M2\\
Thresholds (Kargin) & Rebuilt driver using original modules &
All 30 original fields match exactly. The decreasing-margin runs
use modified code. & \texttt{89d11dd}\newline Audit T, M3\\
Second opinion (Sadoughian) & Original code rerun and paired row check &
Identical hypothesis report. Maximum numeric CSV difference
$2.84\times10^{-13}$. All three accuracy gaps agree over 10,000 cases. & \texttt{bbb7bcc}\newline Audit D\\
\bottomrule
\end{tabular}
\caption{Verification of the main results. Revenue comparisons use
20 quarters, 500 histories and audit seed 42 unless indicated.
We pair outcomes by replication index. Code hashes identify
\texttt{project-m2pi-2026}. Audit codes refer to
\texttt{m2pi-2026} at \texttt{75b7ac6}, under \texttt{docs/audit-2026-08}.
G denotes the simulator check, S and E the two factorial studies,
P the channel, G20 profit, T thresholds and D the second opinion.
M0--M3 are December checks.}
\label{tab:reproducibility-status}
\end{table}

The second-opinion replay used seed 20260605. Zenodo provides open access to the simulation data (\href{https://doi.org/10.5281/zenodo.25381007}{\texttt{10.5281/zenodo.25381007}}) and
the software and \LaTeX{} sources (\href{https://doi.org/10.5281/zenodo.25381222}{\texttt{10.5281/zenodo.25381222}}).
The conditional estimates use the original seven-factor archive
(decompressed SHA-256 prefix \texttt{78e042ef0592}).
In Table~\ref{tab:reproducibility-status}, M0 denotes the reference replay.
M1, M2 and M3 apply the decreasing law to the six-, twenty- and
twelve-attribute runs. In the latter two, the pinned \texttt{config.py}
and \texttt{environment.py} give the full weight vectors and generators.
The original project repositories remain restricted.

\paragraph{Use of AI tools and citation checks}
The authors used AI for coding, drafting and review and retain responsibility
for the paper. An AI assistant checked every cited substantive claim against
primary text for all five sources.

\section{Results}\label{sec:results}
\subsection{Changing the margin law alone}\label{sec:results-baseline}
Changing only the margin law leaves A ahead at the default cutoff.
The paired intervals for $B-A$ and $C-A$ exclude zero. The interval for $C-B$
allows either sign (Table~\ref{tab:margin-only}).

\begin{table}[htbp]
\centering\small
\begin{tabular}{@{}lrrr@{}}
\toprule
Metric & A & B & C\\
\midrule
Net revenue, correction only & 321.726 & 289.104 & 286.562\\
Fraction pursued & .4167 & .2871 & .2876\\
Wins per pursuit & .6355 & .6792 & .6819\\
Net revenue, frozen & 352.772 & 319.096 & 317.724\\
Fraction pursued & .5066 & .3472 & .3517\\
Wins per pursuit & .6083 & .6590 & .6584\\
\bottomrule
\end{tabular}

\smallskip
\begin{tabular}{@{}lrrrr@{}}
\toprule
Pair & Difference & Nominal 95\% interval & $p_t$ & $d_z$\\
\midrule
$B-A$ & $-32.622$ & $[-36.256,-28.988]$ & $1.79\times10^{-54}$ & $-.789$\\
$C-A$ & $-35.164$ & $[-39.167,-31.160]$ & $1.13\times10^{-52}$ & $-.772$\\
$C-B$ & $-2.542$ & $[-5.863,0.780]$ & $.133$ & $-.067$\\
\bottomrule
\end{tabular}
\caption{Means over 500 histories of 20 quarters at seed 42. Rates
average within-history fractions. The lower panel gives post hoc
paired contrasts after correction, with raw two-sided $t$ probabilities.}
\label{tab:margin-only}
\end{table}

\paragraph{Volume and scoring}
After correction A pursues 41.67\% of deals versus 28.71\% in B and
28.76\% in C, averaging 41.52, 28.67 and 28.73 pursuits per history.
Mean net revenue divided by mean pursuits is 7.75, 10.08 and 9.98,
respectively. In a post hoc comparison, changing only A's revenue
score to raw revenue (F3) increases the pursuit share to 99.74\% and
revenue to 352.090, a gain of 30.364 (nominal paired 95\% interval
$[24.299,36.429]$). Scoring changes which deals enter as well as
how many. This comparison cannot establish an optimal pursuit rate.

\paragraph{Original comparison}\phantomsection\label{sec:results-frozen}
At seed 42 the frozen $B-A$ and $C-A$ estimates are
$-33.676$ and $-35.048$. Their nominal paired 95\% intervals are
$[-37.434,-29.917]$ and $[-38.963,-31.132]$, with $d_z=-0.787$
for each to three decimals. Both pass the $0.05/3$ cutoff.
At seeds 42, 1042 and 7042 the frozen $C-B$ differences are
$-1.372$, $-2.269$ and $-3.800$ with nominal intervals
$[-4.610,1.865]$, $[-5.450,0.912]$ and $[-7.142,-0.459]$.
The last interval excludes zero but $p=0.0259$ exceeds $0.05/3$,
the cutoff for three contrasts within each seed.
At the two additional seeds $B-A$ is $-34.396$ and $-32.902$
and $C-A$ is $-36.665$ and $-36.702$, respectively. Only frozen
summaries are available for these seeds.
\subsection{Two composite revisions}
\label{subsec:margin-corrected-official-baseline}
Composite I changes scoring and clipping in addition to the margin law.
Composite II changes scoring, outcomes and communication, without F7 clipping.

\paragraph{Composite I and the narrowing of A's lead}
Xiao reports a local run at seed 42. The committed summary omits
the seed, the driver and the paired-test script. We compared its
printed means with the separate simulator in
Section~\ref{sec:methods-verification}. The lower panel uses the
simulator's paired outcomes. The historical local environment
could not be recovered.

\begin{table}[htbp]
\centering\small
\begin{tabular}{@{}lrrr@{}}
\toprule
Metric & A & B & C\\
\midrule
Net revenue & 361.206 & 361.220 & 363.179\\
Marginal 95\% interval & $[350.146,372.266]$ & $[350.340,372.099]$ & $[352.070,374.288]$\\
Fraction declined & .333 & .397 & .389\\
Wins per pursuit & .529 & .540 & .539\\
Resource efficiency & 5.189 & 5.536 & 5.517\\
Rounds per deal & .000 & .000 & .470\\
\bottomrule
\end{tabular}

\medskip
\begin{tabular}{@{}lrrrrr@{}}
\toprule
Pair & Difference & 95\% interval & $p_t$ & $p_W$ & $d_z$\\
\midrule
$B-A$ & $+0.014$ & $[-3.182,3.210]$ & .99316 & .32248 & .0004\\
$C-A$ & $+1.973$ & $[-1.315,5.262]$ & .23892 & .94746 & .0527\\
$C-B$ & $+1.959$ & $[-0.273,4.192]$ & .08525 & .32360 & .0771\\
\bottomrule
\end{tabular}
\caption{Composite I over 500 histories of 20 quarters. The upper panel transcribes the source summary at \texttt{9566497}.
Intervals are nominal. Compare the raw
two-sided paired $t$ probabilities with $0.05/3$. The signed-rank
probabilities $p_W$ are supplementary.}
\label{tab:composite-i-contrasts}\label{tab:composite-i-margin-corrected-baseline}
\end{table}

With bounded log scoring, $B-A$ is $+0.014$ after correction.
Under the original margin law, changing only the score to bounded log
moves $B-A$ from $-33.676$ to $+4.823$ (post hoc nominal 95\%
interval $[1.947,7.700]$ for the latter). Clipping affects only C.
In Composite I no paired $t$ test meets the adjusted cutoff.
Under the paired normal model, 80\% power at that cutoff requires
approximately $|d_z|=0.145$. This design calculation supplies no
equivalence criterion. For $C-A$ the median difference is $-0.886$
and the mean is positive. The signed-rank test and the mean test
address different features of these asymmetric differences.

B and C decline more deals than A. Their higher observed win fractions
and ratios of realized gross revenue to total pursuit cost do not
identify a filtering effect. The $C-B$ comparison changes visibility,
noise and requests together. The number of rounds measures activity,
with no direct charge in this payoff.

\paragraph{When does the sign change?}
Holding F3 through F6 at the frozen settings, we compared
the four combinations of margin law and score with and without F7.
In all four, the observed mean $C-B$ is negative without clipping
and positive with clipping. With decreasing margins and a bounded log
score, clipping moves $C-B$ from $-0.699$ to $+1.959$. The change
of $+2.659$ has a paired interval of $[0.631,4.686]$ across the
500 replication indices (Bonferroni confidence level 98.75\% per
interval for these four post hoc contrasts). This interval concerns
the change in the gap. The interval for the final gap itself still
contains zero. The four comparisons were selected after examining the
data and remain exploratory.

\paragraph{Who can ask at a tie?}
Another post hoc check changes only F6 from the corrected reference
to a zero band with both sides eligible at a tie. C earns 298.323.
The gap $C-B$ moves from $-2.542$ to $+9.219$ (nominal paired
95\% interval $[6.314,12.123]$ for the latter), a shift of $+11.760$
$[9.955,13.566]$. A still leads C by 23.403. The same switch from
the corrected reference with clipping moves $C-B$ from $+3.838$
to $+12.284$. From Composite I it gives $C-B=+4.713$ $[2.648,6.779]$ and $C-A=+4.727$
$[1.642,7.813]$. These unadjusted intervals use the archived
factorial histories. The next section explains why eligibility matters.
\paragraph{Composite II at high pursuit rates}
The largest mean difference is 1.148 units, about 0.11\% of mean
revenue. All three paired $t$ tests pass the three-comparison cutoff.
Paired estimates in the audit simulator (nominal 95\% intervals) are $B-A=1.148$ $[0.945,1.352]$,
$C-A=0.946$ $[0.739,1.154]$ and $C-B=-0.202$ $[-0.294,-0.110]$.
For $B-A$, $d_z=0.496$ uses the dispersion of paired differences.
Pairing reduces shared variation. Neither that standardized effect
nor the small relative gap establishes equivalence.

\begin{table}[htbp]
\centering\small
\begin{tabular}{@{}lrrrr@{}}
\toprule
Policy & Net revenue [95\% interval] & Win fraction & Declined & Rounds\\
\midrule
A & $1048.002\ [1025,1071]$ & .954 & .014 & .000\\
B & $1049.151\ [1026,1072]$ & .953 & .010 & .000\\
C & $1048.949\ [1026,1072]$ & .954 & .011 & .021\\
\bottomrule
\end{tabular}
\caption{Composite II, 500 histories. Revenue intervals are marginal,
win fractions refer to pursuits and rounds are per deal.}
\label{tab:baseline}
\end{table}

\begin{figure}[htbp]
\centering
\includegraphics[width=.90\linewidth]{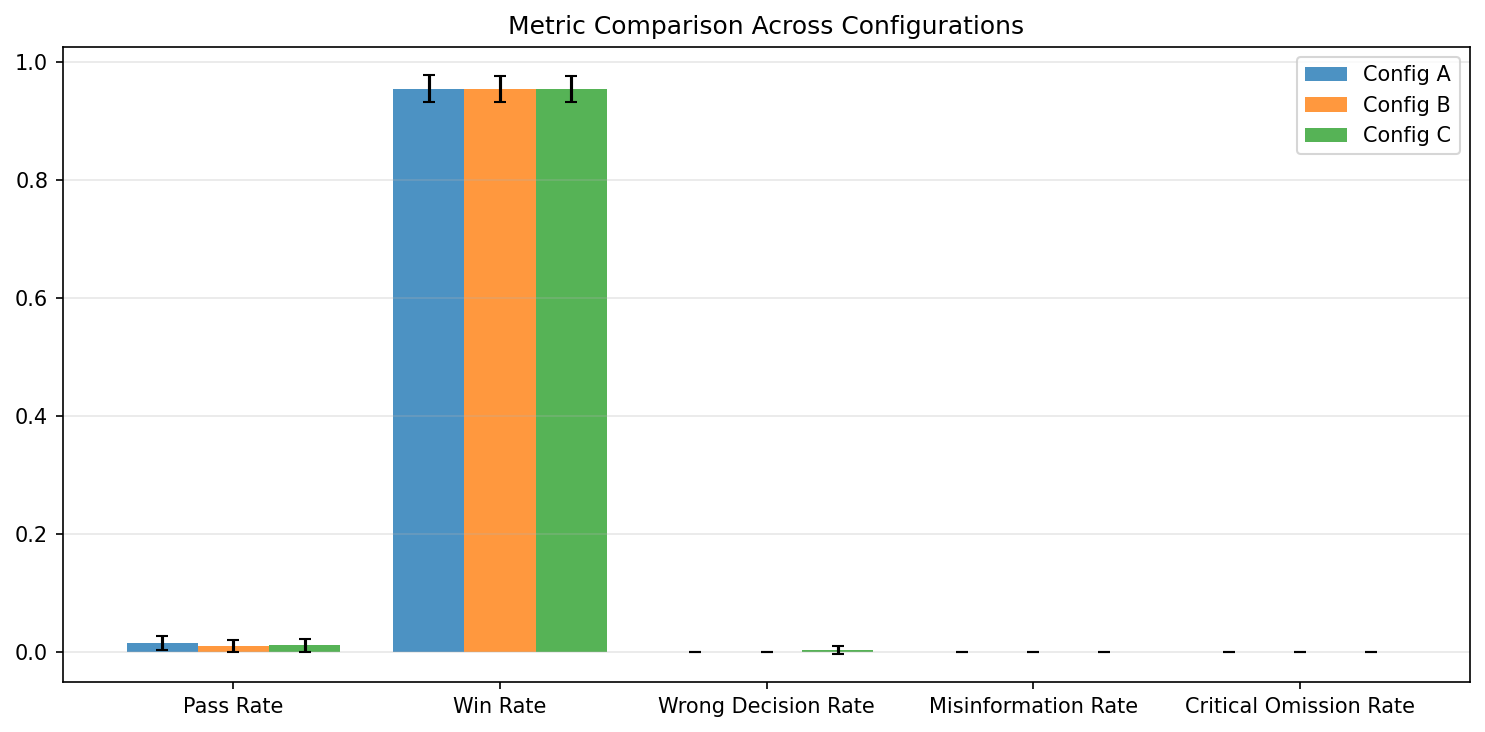}
\caption{Composite II. Bars show means across 500 histories and whiskers
one standard deviation. Pass means declined. The wrong decision rate
compares C with B (0.404\%). A and B are each compared with themselves.
Both channel rates are zero with reliable replies. The last counts all
missing replies, regardless of importance.}
\label{fig:baseline-metrics}
\end{figure}
\subsection{Separating implementation effects}\label{sec:results-decomposition}
We evaluated all $2^7=128$ settings after the endpoint comparisons
in Section~\ref{sec:methods-verification}. F1 changes the margin
law. F2 changes linear to logarithmic scoring and F3 changes the scaling
and upper bound on that score. F4 changes both the revenue term and
the resource-adequacy cap in the win model. F5 adds the engagement fee.
F6 is the 0.15 band with only yes voters eligible at a tie
\emph{minus} the zero band with both sides eligible at a tie. F7 clips noisy
observations before scoring. Table~\ref{tab:f2-f7} reports F2 through F7. The F6 switch changes two rules. With exact replies, extra rounds
away from ties cannot change the decision, use no random draws
and cost nothing. Thus only the eligibility rule at a tie can
affect revenue through F6 in this design.

For each configuration and replication index $r$, let $\Pi_r(f,b)$ be
net revenue at margin setting $f$ and other settings $b$. We compute
\[
 D_r^{(1)}=2^{-6}\sum_{b\in\{0,1\}^6}
   [\Pi_r(1,b)-\Pi_r(0,b)].
\]
We use 500 such differences for inference, keeping the same seed and
20-quarter horizon as in the source comparison. Pairing by index does
not guarantee identical deals across beta laws. The local comparison
uses only the pair at the frozen settings of the other factors.

\begin{table}[htbp]
\centering\small
\begin{tabular}{@{}lrrrrr@{}}
\toprule
Config. & Local & Mean F1 & 99.7619\% interval & $d_z$ & Adjusted $p$\\
\midrule
A & $-31.046$ & $-28.094$ & $[-42.266,-13.921]$ & $-.271$ & $5.86\times10^{-8}$\\
B & $-29.992$ & $-27.384$ & $[-41.353,-13.416]$ & $-.268$ & $8.60\times10^{-8}$\\
C & $-31.161$ & $-26.858$ & $[-40.833,-12.882]$ & $-.262$ & $1.69\times10^{-7}$\\
\bottomrule
\end{tabular}
\caption{Decreasing minus increasing margin law. Inference applies
only to the mean across the 64 pairs. Monte Carlo standard errors
of the local differences are 3.607, 3.536 and 3.479 for A, B and C.
The two-sided paired $t$
family comprises 21 main effects with Bonferroni threshold $0.05/21$.}
\label{tab:f1-effect}
\end{table}

\begin{table}[htbp]
\centering\small
\begin{tabular}{@{}llrrrr@{}}
\toprule
Switch & Config. & Mean & 99.7619\% interval & $d_z$ & Adjusted $p$\\
\midrule
F2 & A & $62.780$ & $[60.110,65.451]$ & $3.210$ & $7.76\times10^{-264}$\\
F2 & B & $94.489$ & $[91.159,97.818]$ & $3.875$ & $1.39\times10^{-301}$\\
F2 & C & $91.722$ & $[88.466,94.977]$ & $3.847$ & $4.09\times10^{-300}$\\
\addlinespace[2pt]
F3 & A & $168.088$ & $[161.279,174.897]$ & $3.371$ & $1.53\times10^{-273}$\\
F3 & B & $208.470$ & $[201.180,215.761]$ & $3.905$ & $3.71\times10^{-303}$\\
F3 & C & $202.536$ & $[195.411,209.661]$ & $3.882$ & $5.98\times10^{-302}$\\
\addlinespace[2pt]
F4 & A & $450.103$ & $[431.676,468.531]$ & $3.336$ & $1.98\times10^{-271}$\\
F4 & B & $430.512$ & $[412.617,448.406]$ & $3.286$ & $2.04\times10^{-268}$\\
F4 & C & $432.237$ & $[414.400,450.074]$ & $3.309$ & $7.48\times10^{-270}$\\
\addlinespace[2pt]
F5 & A & $-78.257$ & $[-79.756,-76.757]$ & $-7.128$ & $<10^{-308}$\\
F5 & B & $-73.321$ & $[-74.746,-71.896]$ & $-7.025$ & $<10^{-308}$\\
F5 & C & $-73.923$ & $[-75.360,-72.486]$ & $-7.026$ & $<10^{-308}$\\
\addlinespace[2pt]
F6 & A & $0$ & $[0,0]$ & --- & $1$\\
F6 & B & $0$ & $[0,0]$ & --- & $1$\\
F6 & C & $-6.972$ & $[-7.581,-6.364]$ & $-1.564$ & $5.46\times10^{-135}$\\
\addlinespace[2pt]
F7 & A & $0$ & $[0,0]$ & --- & $1$\\
F7 & B & $0$ & $[0,0]$ & --- & $1$\\
F7 & C & $2.576$ & $[1.990,3.162]$ & $0.601$ & $5.22\times10^{-34}$\\
\bottomrule
\end{tabular}
\caption{Remaining main effects in the same 21-test family as
Table~\ref{tab:f1-effect}. Each entry averages the indicated change
over the 64 settings of the other switches. For a structural zero
the standardized effect is undefined and the analysis assigns $p=1$.}
\label{tab:f2-f7}
\end{table}

Seventeen main effects meet the threshold
(Tables~\ref{tab:f1-effect} and~\ref{tab:f2-f7}). The remaining four are
structural zeros for F6 and F7 in A and B. The exploratory
Benjamini--Hochberg screen at 5\% within each configuration flags
16, 16 and 72 of 120 interactions in A, B and C. Only 26 can be
nonzero in A or B since neither uses F6 or F7.
F5 is an accounting identity. Removing the unit fee adds exactly the
number of pursuits, with decisions fixed. No minimum effect of practical
interest was set. Across the 64 pairs, F1 ranges from $-86.112$ to
$-0.903$ in A, $-71.537$ to $-0.885$ in B and $-76.812$ to $-0.885$ in C.

The change from frozen to Composite I raises mean revenue by
8.434, 42.124 and 45.456 in A, B and C. Subtracting the average F1
effect from these shifts would mix different comparisons. A conditional
check illustrates the distinction. With the other rules frozen,
correcting the margin changes $B-A$ from $-33.676$ to $-32.622$.
Then changing the score to a bounded logarithm moves $B-A$ to
$+0.014$ with nominal interval $[-3.182,3.210]$. Finally adding F7
moves the observed $C-B$ from $-0.699$ to $+1.959$ with final interval
$[-0.273,4.192]$. Both final intervals include zero.
If we change scoring and clipping first, the subsequent effect of
the margin correction is $-15.492$, $-20.302$ and $-18.921$.
These post hoc steps depend on their order.

\paragraph{Eight-factor follow-up}
We split F4 into the win model's revenue term (F4a) and the
resource-adequacy cap (F4b). In the archived eight-factor code
these switches are named F4 and F8, respectively. After the same endpoint check we evaluated
all $2^8=256$ settings. After the seven-factor results, we specified six tests for the split
before running the follow-up on the same seed schedule. Across the expanded
design the descriptive F1 means are $-27.336$, $-26.808$ and $-26.305$.
They average over a different set of settings.

\begin{table}[htbp]
\centering\small
\begin{tabular}{@{}llrrrr@{}}
\toprule
Change & Config. & Mean & 99.1667\% interval & $d_z$ & Adjusted $p$\\
\midrule
F4a & A & 445.021 & $[428.988,461.053]$ & 3.288 & $4.09\times10^{-269}$\\
 & B & 424.805 & $[409.299,440.312]$ & 3.245 & $1.65\times10^{-266}$\\
 & C & 426.553 & $[411.077,442.029]$ & 3.265 & $1.02\times10^{-267}$\\
F4b & A & 5.083 & $[4.534,5.632]$ & 1.096 & $6.54\times10^{-87}$\\
 & B & 5.706 & $[5.150,6.263]$ & 1.215 & $1.07\times10^{-99}$\\
 & C & 5.684 & $[5.140,6.229]$ & 1.236 & $6.85\times10^{-102}$\\
\bottomrule
\end{tabular}
\caption{F4a replaces normalized revenue with raw revenue. F4b removes the adequacy cap. Mean changes in net revenue use 128 pairs per switch,
500 histories and 20 quarters. The two-sided paired $t$ tests and
intervals use the separate Bonferroni family of six.}
\label{tab:eight-factor}
\end{table}

The F4a and F4b estimates sum to the seven-factor F4 contrast
(450.103, 430.512 and 432.237 in A, B and C). The largest absolute
residual using unrounded estimates was $1.14\times10^{-13}$.
This identity follows from averaging the two paths across each
two-by-two square. It does not allocate the change between source
versions. In A, for example, uncapping adequacy adds about 10.05 with
normalized revenue but only 0.118 with raw revenue. The corresponding
conditional effects are 11.31 and 0.102 in B and 11.27 and 0.101 in C.
These exploratory comparisons show why the starting point matters.
\subsection{Exploratory comparisons}\label{sec:results-explorations}
\subsubsection{Discounted net profit with twenty attributes}
Under the decreasing-margin law, C leads B by 25.782 units of mean
discounted net profit. A and B both lose money on average. C earns
3.868, with an individual 95\% interval of $[-0.532,8.267]$. Thus
a clear advantage over B coexists with uncertainty about whether C
beats the zero profit of pursuing no deals.

Under the submitted increasing-margin law C leads B by 24.720 and
B leads A by 77.921. All three paired comparisons meet the adjusted
threshold in that 500-history run. The two runs use the baseline
scenario and seed 42. In A, B and C respectively, the mean fractions
declined are 0.066, 0.345 and 0.486 under the increasing law and
0.082, 0.390 and 0.511 under the decreasing law. More selective
policies earn more here, but they also pursue different deals and
spread a fixed budget over different sets of opportunities.

\begin{table}[htbp]
\centering\small
\begin{tabular}{@{}lrrrr@{}}
\toprule
Margin law & $M$ & A & B & C\\
\midrule
Increasing, nested sample & 200 & $-25.211$ & 52.175 & 76.849\\
Increasing, original & 500 & $-31.930$ & 45.992 & 70.712\\
Decreasing, sensitivity & 500 & $-111.200$ & $-21.914$ & 3.868\\
\bottomrule
\end{tabular}

\medskip
\begin{tabular}{@{}lrrr@{}}
\toprule
Setting & $B-A$ & $C-A$ & $C-B$\\
\midrule
Increasing, 200 & 77.386 & 102.060 & 24.674\\
 & $[73.114,81.658]$ & $[96.351,107.769]$ & $[20.800,28.549]$\\
Increasing, 500 & 77.921 & 102.641 & 24.720\\
 & $[75.245,80.597]$ & $[98.991,106.292]$ & $[22.147,27.293]$\\
Decreasing, 500 & 89.286 & 115.067 & 25.782\\
 & $[86.851,91.720]$ & $[112.189,117.945]$ & $[24.018,27.545]$\\
\bottomrule
\end{tabular}
\caption{Twenty-quarter discounted net profit and paired differences
with nominal 95\% intervals. The first 200 histories are a subset of
the original 500 and provide no independent replication.}
\label{tab:profit-variant-ordering}
\end{table}
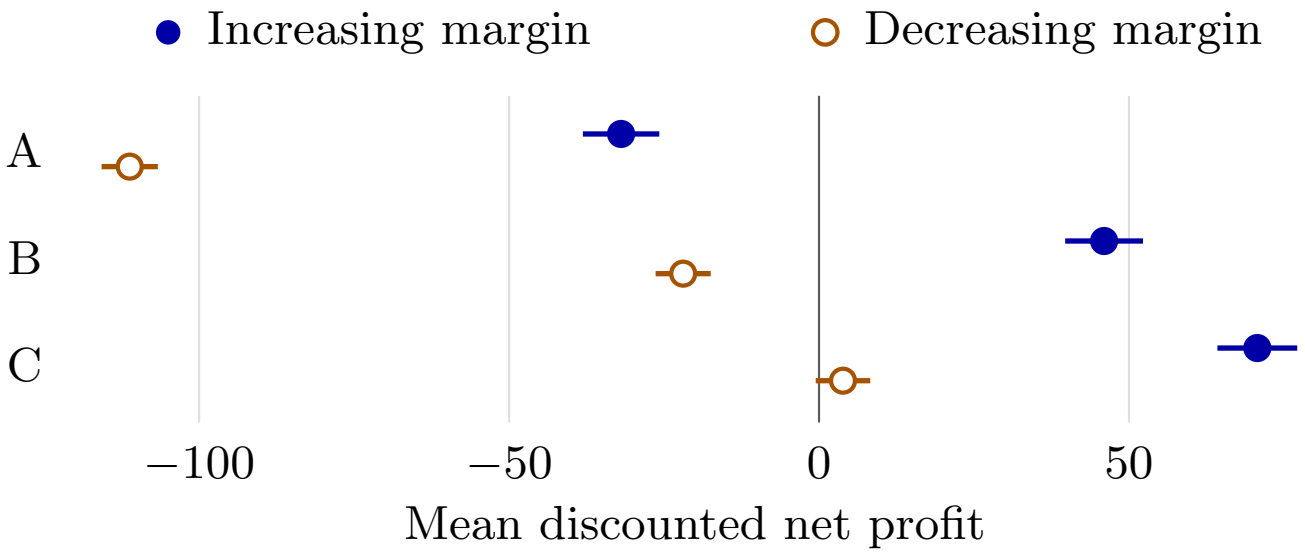
\begin{figure}[htbp]
\centering
\begin{tikzpicture}[x=0.041cm,y=0.60cm,font=\footnotesize]
\foreach \t in {-100,-50,0,50} {
\draw[gray!25] (\t,.5) -- (\t,4.1);
\node[below] at (\t,.45) {$\t$};
}
\draw[black!65] (0,.5)--(0,4.1);
\node at (-20,-.65) {Mean discounted net profit};
\fill[blue!65!black] (-105,4.8) circle (2.3pt);
\node[right] at (-102,4.8) {Increasing margin};
\draw[orange!65!black,thick] (1,4.8) circle (2.3pt);
\node[right] at (4,4.8) {Decreasing margin};
\node[left] at (-122,3.50) {A};
\draw[blue!65!black,line width=1pt] (-38.092,3.68)--(-25.767,3.68);
\draw[blue!65!black,fill=blue!65!black,thick] (-31.930,3.68) circle (2.25pt);
\draw[orange!65!black,line width=1pt] (-115.737,3.32)--(-106.662,3.32);
\draw[orange!65!black,fill=white,thick] (-111.200,3.32) circle (2.25pt);
\node[left] at (-122,2.32) {B};
\draw[blue!65!black,line width=1pt] (39.716,2.50)--(52.268,2.50);
\draw[blue!65!black,fill=blue!65!black,thick] (45.992,2.50) circle (2.25pt);
\draw[orange!65!black,line width=1pt] (-26.359,2.14)--(-17.469,2.14);
\draw[orange!65!black,fill=white,thick] (-21.914,2.14) circle (2.25pt);
\node[left] at (-122,1.14) {C};
\draw[blue!65!black,line width=1pt] (64.272,1.32)--(77.152,1.32);
\draw[blue!65!black,fill=blue!65!black,thick] (70.712,1.32) circle (2.25pt);
\draw[orange!65!black,line width=1pt] (-0.532,0.96)--(8.267,0.96);
\draw[orange!65!black,fill=white,thick] (3.868,0.96) circle (2.25pt);
\end{tikzpicture}
\caption{Mean discounted net profit under the two competition--margin
relationships, with individual 95\% intervals over 500 histories.
The vertical line marks the payoff from pursuing no deals.
Paired differences require the intervals in
Table~\ref{tab:profit-variant-ordering}.}
\label{fig:profit-variant-500-bars}
\end{figure}

The two margin laws give the same ordering in this calibration.
Relative to the six-attribute experiment, the objective, win probabilities,
attributes and information rules all change. Within the twenty-attribute
experiment, B and C use the same role weights. C initially omits hidden
fields, rescales weights over available fields and may acquire noisy
replies. The $C-B$ difference measures these rules together. It cannot
tell us whether restricting access alone would improve profit.
\subsubsection{Channel reliability in Composite II}\label{sec:results-reliability}
At threshold 0.50, C pursues about 99\% of deals. Composite~II
applies the CEO tie-break to the initial tally for comparison only.
The mean fraction of final decisions differing from that benchmark
is 0.00133 in the baseline. At the same cutoff and zero band with flag and omission probabilities
both set to 0.05, the mean flagged and missing fractions are 0.026 and 0.024. We divide each
count by the number of requests in the history and assign zero for
a history without requests. The field named \texttt{critical\_omission\_rate}
does not test the importance of the missing information.

\begin{table}[htbp]
\centering\small
\begin{tabular}{@{}lrrr@{}}
\toprule
Flag, omission & Threshold & Mean change [95\% interval] & $d_z$\\
\midrule
.05, .05 & .50 & $-0.013\ [-0.085,0.058]$ & $-.016$\\
.20, .05 & .50 & $-0.022\ [-0.093,0.049]$ & $-.027$\\
.05, .20 & .50 & $+0.035\ [-0.036,0.107]$ & $+.043$\\
.05, .05 & .65 & $+0.219\ [-0.282,0.720]$ & $+.038$\\
.20, .05 & .65 & $-0.239\ [-0.770,0.292]$ & $-.039$\\
.05, .20 & .65 & $+0.064\ [-0.419,0.547]$ & $+.012$\\
\bottomrule
\end{tabular}
\caption{C net revenue relative to a reliable channel at the same
threshold and zero band. The source table reports 500 paired histories. The first column gives
the configured probabilities. Intervals are nominal.}
\label{tab:reliability}
\end{table}

All six reported intervals include zero. The table in the sweep notes specifies
500 histories for these comparisons, while the general description
states 100 to 200. Row three's interval and $d_z$ are consistent
with 500 under a paired $t$ calculation. Paired records are missing. A separate summary for 200 histories reports that
widening the band from 0 to 0.10 raised rounds per deal from 0.02184
to 0.03302 at threshold 0.50 and from 0.17148 to 0.24336 at 0.70.
Requests per history rose from 10.38 to 12.51 and from 85.22 to 99.19.
The summary reports no change in total revenue in any pair at either threshold.
This agrees with the voting rule. With exact replies, widening the
band alone adds rounds only where the majority cannot change. Ties
already admit both sides in Composite II. With unreliable replies
the extra random draws could affect later observations, so the
argument applies to a fixed initial vote profile on a given deal.
\subsubsection{What a second review changes}
\label{sec:results-second-opinion}
In D, review corrected 964 errors and introduced 391 errors among
10,000 cases. Accuracy rose from 78.97\% to 84.70\%, a paired gain
of 5.73 percentage points (95\% interval $[5.02,6.44]$).
The reviewer could inspect all raw facts. The final score was
$0.65$ times the initial score plus $0.35$ times the reviewer score. The gain includes access to information, fresh
observations and the scoring rule. It does not measure the effect
of reviewer independence alone.

Across configurations, C scored 78.60\% and D scored 84.70\%.
Their 6.10-point difference ($[5.15,7.05]$) equals the 5.73-point
within-D gain plus a pre-review difference of 0.37 points
($[-0.63,1.37]$). C and D use the same first-pass rules on the same worlds with
separate noise streams. The pre-review difference is compatible with
sampling variation. The within-D comparison holds the initial decision
fixed for each case.

A and B reached 87.00\% and 87.01\% accuracy. Mean process costs
in A through D were 470.29, 482.74, 178.20 and 295.69. Mean times
were 1, 1, 4.52 and 5.52 in simulation units. D includes a fixed one-unit review delay. These
outcomes do not measure net revenue.

False consensus occurred in 2.64\% of C trials and 2.27\% of D trials.
Roles lacked 2.15 important facts on average in both groups. Both
diagnostics precede review, so neither difference measures its effect.
Mean signed confidence residuals were $-0.063$ and $-0.180$,
respectively. The larger negative residual in D means that average
confidence fell further below accuracy. It does not by itself quantify
calibration across confidence levels.

The archived test of review within D (H6) uses a one-sided $t$ test on within-D changes
in correctness ($p=1.40\times10^{-55}$). The D versus C test (H3) uses a one-sided exact
sign test on the 1,491 discordant cases favouring D and 881 favouring C
($p=1.46\times10^{-36}$). The reported intervals are two-sided and
unadjusted. We report accuracy gains in percentage points.
\subsubsection{Decision thresholds in the twelve-attribute model}
The communication budget is fixed. The first two rows of
Table~\ref{tab:tymofii-threshold-sensitivity} reproduce the July summaries from a temporary driver that set the two
utility thresholds on the archived code. The December sensitivity
check reconstructed the driver with the same design and replaced
$\mathrm{Beta}(2+2s,5)$ by $\mathrm{Beta}(2,5+2s)$, where $s$
is competition. Each row uses 500 histories of 20 quarters and
seed 42.

\begin{table}[htbp]
\centering\small
\begin{tabular}{@{}lcrrrr@{}}
\toprule
Margin vs. competition & $\theta$ & B & C & $C-B$ & 95\% interval\\
\midrule
Increasing & .40 & 567.025 & 566.557 & $-0.468$ & $[-1.706,0.769]$\\
Increasing & .50 & 493.108 & 490.465 & $-2.642$ & $[-5.621,0.337]$\\
Decreasing & .40 & 555.000 & 553.669 & $-1.330$ & $[-2.759,0.098]$\\
Decreasing & .50 & 468.478 & 465.670 & $-2.808$ & $[-5.751,0.135]$\\
\bottomrule
\end{tabular}

\medskip
\begin{tabular}{@{}clrrrrr@{}}
\toprule
$\theta$ & Policy & Agreement & $q_{00}$ & $q_{01}$ & $q_{10}$ & Rounds/deal\\
\midrule
.40 & B & .750 & .050 & .216 & .034 & .000\\
.40 & C & .748 & .051 & .216 & .036 & .192\\
.50 & B & .657 & .174 & .093 & .250 & .000\\
.50 & C & .654 & .177 & .090 & .256 & .658\\
\bottomrule
\end{tabular}
\caption{Mean net revenue, paired differences before rounding and
nominal intervals within each setting. The lower panel describes only
the original increasing-margin runs. We calculate
$q_{01}=1-\mathrm{agreement}-q_{10}$ before rounding.}
\label{tab:tymofii-threshold-sensitivity}
\end{table}

Moving from 0.50 to 0.40 increases observed mean revenue by 15.0\%
for B and 15.5\% for C under the original law, and by 18.5\% and
18.9\% under the decreasing law. Uncertainty for the change between
thresholds was not reported. In B, lowering the cutoff reduces the false-rejection fraction
from 0.250 to 0.034 but increases false pursuits from 0.093 to 0.216.
C shows the same trade-off and uses fewer rounds per deal.
All four $C-B$ estimates are negative and their intervals include
zero. This does not establish equivalence. This comparison
changes visibility, noise and communication together. To assess the
increment from allowing requests within C, compare C with its
no-communication counterpart C0 on paired histories. C and C0 use separate
observation-noise streams. The driver included C0 and O, but its archived
threshold summary retains revenue means only for B and C.

\section{Where the result transfers, and where it does not}
\label{app:transfer}

Full access is costless in A and B. To test whether A is feasible,
charge for acquiring and processing information. Measure capacity,
the cost of failed pursuits and how well specialist scores predict
outcomes. The \hyperref[app:transfer-selection]{supplement} pairs twelve settings with six conjectures.

\subsection{When can a request change a decision?}
\label{sec:transfer-trigger}
Table~\ref{tab:configs} gives the default bands and who can ask at a tie.
Four of the 32 vote profiles tie under the default weights.
With five equally weighted roles, no profile qualifies at the
zero band of Composite~II because no tally equals 0.5. At a band of 0.15, tallies of 0.4 and 0.6
qualify, giving 20 eligible profiles under equal weights.
A request also requires a voter with a hidden attribute and a round
remaining. Away from a tie only the lower-weight side may revise
its votes, so a strict majority cannot reverse on that deal.
At a tie, only yes voters may ask in the reference and Composite~I,
whereas either side may ask in Composite~II. The CEO settles any remaining tie at the final vote.

At equal weights, either dissenter in a 3--2 vote may ask at 0.15.
Neither can overturn the majority. With role weights a tie can change.
In Composite~II the baseline reversal fraction averaged 0.00133.
The 200-history summary in Section~\ref{sec:results-reliability}
reports more rounds at a wider band with exact replies but no revenue
change. Equal revenue alone cannot establish identical decisions.
With unreliable replies, additional draws can affect later deals.

\subsection{Six tests of transfer}
\paragraph{Costly pursuit}
On the same opportunities, vary the cost of failed pursuits alone
and hold capacity fixed. If the profit gap $C-B$ narrows as this
cost rises, the proposed advantage of greater selectivity weakens.

\paragraph{Conditional escalation}
Record initial and final decisions even for cases never referred.
A strict majority reversal contradicts one-sided updating. Count ties separately.

\paragraph{Systematic second opinion}
Review gained 5.73 percentage points in accuracy
(Section~\ref{sec:results-second-opinion}). Vary access while fixing
scoring and observation. A similar gain with restricted access weakens
the access explanation. Accuracy cannot be ranked against revenue.

\paragraph{Expert committees}
Compare a chair's casting vote with an extra round of discussion on
the same cases. Record both the votes and the outcome against an
external criterion. If discussion corrects more errors, the proposed
advantage of adjudication fails.

\paragraph{Combining local decisions}
Weighted binary votes discard score magnitudes. Compare votes with
pooled scores and a rule based on estimated role error rates, using
separate estimation and evaluation samples. Test whether the interval rules out a meaningful reduction in regret.

\paragraph{Partitioning context}
Vary the amount of information while holding the scoring rule and
payoff fixed. Measure the cost and accuracy of full access at each
size. A persistent lead for full access would count against a
crossover in the tested range.

\subsection{Auditing a change of model}
Reproduce the endpoints and vary each contested rule separately.
Test interactions, as illustrated by the dependence of the adequacy
effect on the revenue term in Section~\ref{sec:results-decomposition}.

\subsection{Limits of the comparison}
The panel cannot test a process in which both sides may reconsider
a strict majority. The model also leaves out learning across cases
and objectives such as procedural legitimacy. These require different
decision rules or outcomes. The experiments identify no general
advantage for limiting information, and a non-significant contrast
does not establish equivalence.

\section{Conclusion and future work}\label{sec:conclusion}
\subsection{Conclusion}\label{sec:conclusion-takeaway}
At seed 42 the margin correction lowers mean revenue by 30--31
units locally and 27--28 on average across 64 settings. It changes
both level and slope. A leads at the default cutoff and pursues more
deals. B and C earn more per pursuit in aggregate. Allowing both
sides to request information at a tie reverses their ranking in the
corrected reference. Neither comparison isolates access.

Composite I leaves the ranking uncertain. Composite II detects gaps
of at most 0.11\% of mean revenue. Neither establishes equivalence.
With twenty attributes C leads on discounted profit under both margin
laws. Under decreasing margins the sign of C's expected profit remains
uncertain. To estimate the benefit of limiting information, vary access
while holding payoff, scoring and communication fixed.
\subsection{Future work}\label{sec:conclusion-future}
\paragraph{Communication records}
The market summaries aggregate requests and the classification code
saves counts. Log attempts by case, round, parties, item, delivery and cost.
Include cases without requests. Save individual and collective decisions
before and after communication and report review reversals separately.
\paragraph{Which mechanisms matter within the twenty-attribute model?}
On matched worlds, remove pursuit and failure costs with decisions
fixed. Separately revalue wins as $\max\{x_{j,1}(1+\epsilon_j),0\}$
with costs fixed, removing margin, upside, credit and discounting together.
Save deal-level receipts and costs. Check that full access recovers B's
scores in C. Then retain restricted access and set rounds to zero, as a
zero band still permits ties. Match pursuit counts within quarters to
study selection. Report paired changes in $C-B$ and $B-A$, then cross
changes to test interactions. These tests concern only the extended model.
\paragraph{Communication and decision rules}
Pre-draw omissions, noise and directional shifts on separate streams.
Compare each with exact replies at fixed vote profiles. Report tie
frequencies and conditional reversal rates. Vary error correlations
and test a common score based on the win model. Predicting wins need
not maximize profit. Archive a reference run with revised margin,
voting and numerical specifications.

\section{Author contributions}
\label{sec:credit}
Roles follow the CRediT taxonomy.

\textbf{Mehdi Bozzo-Rey:} Conceptualization, Methodology, Supervision, Project administration, Validation, Formal analysis, Software, Writing (original draft), Writing (review and editing).
Problem formulation, written specification, deviation register, audit protocol, reference baseline, seven-factor harness, factorial analysis including the eight-factor follow-up, revision checks and manuscript integration with AI assistance.

\textbf{Samprit Ghosh:} Software, Methodology, Formal analysis, Investigation, Visualization.
Twenty-attribute discounted-net-profit variant, its scenario registry, and the statistical comparison machinery.

\textbf{Tymofii Kargin:} Software, Methodology, Investigation, Data curation.
Common-random-number design and project worked example, the expected-value benchmark and ablation framework, and the decision-threshold sensitivity study.

\textbf{Prangya Parida:} Software, Formal analysis, Investigation, Data curation, Visualization.
Identification and correction of the gross-margin direction defect, the five-hundred-replication regeneration and its committed result files, the unreliable-channel scenarios, and the baseline plot reproduced in Figure~\ref{fig:baseline-metrics}.

\textbf{Reza Sadoughian:} Software, Formal analysis, Investigation, Validation, Data curation, Writing (review and editing).
Latent-fact second-opinion model and its committed outputs, the mathematical definitions of the failure-mode diagnostics, and the pinned reproducibility procedure.

\textbf{Mei Xiao:} Software, Formal analysis, Investigation.
Corrected-specification implementation covering the gross-margin law, the utility transformations, and the resource-allocation clarification, and the corresponding baseline comparison.

\section{Acknowledgement}
\label{sec:ack}
We thank the Pacific Institute for the Mathematical Sciences (PIMS) and Prairies Canada for organizing the Math to Power Industry (M2PI) program, and the workshop organizers for their support throughout the three weeks.

\appendix
\section{Default parameters}
\label{app:params}
Table~\ref{tab:defaults} gives the six-attribute reference values.

\begin{table}[ht]
\centering\small
\begin{tabular}{lll}
\hline
Quantity & Symbol & Default \\
\hline
Horizon & $T$ & $20$ quarters \\
Market centre & $\mu$ & $(0.5,\,0.5,\,0.3)$ \\
Market persistence & $A$ & $\mathrm{diag}(0.7,\,0.8,\,0.6)$ \\
Innovation covariance & $\Sigma$ & $\mathrm{diag}(0.04,\,0.03,\,0.05)$ \\
Deal arrival rate & $(\lambda_0, \lambda_1)$ & $(3,\,4)$ \\
Revenue (log scale) & $(\mu_r, \sigma_r)$ & $(1.5 + s_t^{(1)},\,0.8)$ \\
Complexity & $(\alpha_c, \beta_c)$ & $(2,\,5 - 3 s_t^{(3)})$ \\
Frozen margin & $(\alpha_m, \beta_m)$ & $(2 + 2 s_t^{(2)},\,5)$ \\
Corrected margin & $(\alpha_m,\beta_m)$ & $(2,\,5+2s_t^{(2)})$ \\
Band, fee, shock s.d. & $(\delta,c_0,\sigma_{\rm rev})$ & $(0.15,1,0.1)$ \\
Resource & $(k, \theta)$ & $(2,\,1 + 2 x_2)$ \\
Time to close & $\mu_{tc}$ & $1.5$ \\
Observation noise & $\sigma_{\text{noise}}$ & $0.3$ \\
Decision threshold & $\theta_i$ & $0.5$ \\
Communication rounds & $R_{\max}$ & $3$ \\
Win-model coefficients & $\beta$ & $(-1.0,\,0.8,\,-0.5,\,0.3,\,0.4,\,-0.6,\,1.0)$ \\
Resource budget, cost & $(B, c)$ & $(10.0,\,0.1)$ \\
Voting weights & $\alpha$ & $(0.30,\,0.20,\,0.15,\,0.20,\,0.15)$ \\
Replications & $M$ & $500$ \\
\hline
\end{tabular}
\caption{Reference defaults. The correction changes only the margin row.}
\label{tab:defaults}
\end{table}
\section{Implementation choices in the frozen model}\label{app:register}
The register distinguishes decisions made in the original code from
the changes investigated here. DR10 is the only rule changed in the
margin-only run.
\begin{table}[htbp]
\centering\footnotesize
\begin{tabular}{@{}lp{.85\linewidth}@{}}
\toprule
ID & Frozen rule or discrepancy with the brief\\
\midrule
DR1 & Stop requests if $|S-0.5|>0.15$. Floating-point arithmetic affects the endpoints.\\
DR2 & Every pursuit costs one additional unit.\\
DR3 & Scores use scales of 50 for revenue, 10 for resources and 6 for time.\\
DR4 & Win probability uses normalized, capped revenue.\\
DR5 & The signs of the win coefficients follow the intended directions.\\
DR6 & Resource adequacy uses a denominator floor of 0.01 and a cap of 2.\\
DR7 & In A, B and C the CEO resolves a final tie within $|S-0.5|<10^{-9}$. The brief specifies this only for C.\\
DR8 & Voters opposite the provisional outcome request their most heavily weighted hidden attribute and receive its true value. At equality yes voters can request.\\
DR9 & The frozen C omits the CEO summaries and Sales demand signal. See Section~\ref{sec:model-official} for the implications.\\
DR10 & The numerical default increases expected margin despite the stated direction.\\
DR11 & The market starts at $\mu$. Arrival intensity and the second complexity shape parameter have floors of 0.1 and 0.5.\\
DR12 & The configuration header overstates agreement with the brief.\\
DR13 & The reversal field counts deals where at least one final vote differs from its initial value, as in Composite I and the 12- and 20-attribute models. Composite II instead compares collective decisions.\\
\bottomrule
\end{tabular}
\caption{Frozen implementation register, with the meaning of the reversal measure made explicit in DR13.}
\label{tab:register}
\end{table}
\section{Sensitivity settings and scenario registry}
\label{app:sensitivity}
The reference grid in Table~\ref{tab:sensitivity} gives the planned
ranges. It is separate from the full factorial experiments.

\begin{table}[!htbp]
\centering\small
\begin{tabular}{lll}
\hline
Parameter & Default & Range \\
\hline
Observation noise $\sigma_{\text{noise}}$ & $0.3$ & $[0.05,\,0.8]$ \\
Communication budget $R_{\max}$ & $3$ & $\{0,1,2,3,5\}$ \\
Resource budget $B$ & $10$ & $[5,\,20]$ \\
Horizon $T$ & $20$ & $\{10,20,40\}$ \\
Decision threshold $\theta_i$ & $0.5$ & $[0.3,\,0.7]$ \\
Voting weights $\alpha$ & see Table~\ref{tab:defaults} & equal vs.\ CEO-heavy \\
\hline
\end{tabular}
\caption{Reference sensitivity ranges. Inclusion does not imply that every combination was run.}
\label{tab:sensitivity}
\end{table}
Table~\ref{tab:scenario-registry-samprit} defines the fifteen settings
of the twenty-attribute experiment. Each non-baseline setting changes
one parameter or group relative to the baseline. The registry documents
the design. We checked the baseline and its margin variant. We have
not verified execution of the other fourteen settings.
\begin{table}[htbp]
\centering\footnotesize
\begin{tabular}{@{}p{0.22\textwidth}p{0.26\textwidth}p{0.44\textwidth}@{}}
\hline
Scenario & Stress-test axis & Parameter override \\
\hline
\texttt{baseline} & Reference case & Default calibration \\
\texttt{high\_demand} & Market demand & $\mu_1 = 0.8$ \\
\texttt{low\_demand} & Market demand & $\mu_1 = 0.2$ \\
\texttt{high\_competition} & Competition & $\mu_2 = 0.8$ \\
\texttt{high\_disruption} & Technology disruption & $\mu_3 = 0.7$ \\
\texttt{volatile\_market} & Market volatility & $\Sigma = \mathrm{diag}(0.10,\,0.08,\,0.12)$ \\
\texttt{stable\_market} & Market volatility & $\Sigma = \mathrm{diag}(0.01,\,0.01,\,0.01)$ \\
\texttt{scarce\_resources} & Resource capacity & $B = 5$ \\
\texttt{abundant\_resources} & Resource capacity & $B = 20$ \\
\texttt{low\_noise} & Communication noise & $\sigma_{\text{noise}} = 0.1$ \\
\texttt{high\_noise} & Communication noise & $\sigma_{\text{noise}} = 0.6$ \\
\texttt{no\_communication} & Communication budget & $R_{\max}=0$ \\
\texttt{high\_communication} & Communication budget & $R_{\max}=5$ \\
\texttt{equal\_voting} & Governance weights & $\alpha=(0.20,\,0.20,\,0.20,\,0.20,\,0.20)$ \\
\texttt{ceo\_heavy} & Governance weights & $\alpha=(0.50,\,0.15,\,0.10,\,0.15,\,0.10)$ \\
\hline
\end{tabular}
\caption[Scenario registry for the discounted-net-profit variant.]{Scenario registry for the discounted-net-profit variant. Market coordinates follow demand, competition and disruption. Governance weights follow CEO, CFO, CTO, Sales and Operations.}
\label{tab:scenario-registry-samprit}
\end{table}

\makeatletter\let\@biblabel\@defaultbiblabelstyle\makeatother
\providecommand{\bysame}{\leavevmode\hbox to3em{\hrulefill}\thinspace}
\providecommand{\MR}{\relax\ifhmode\unskip\space\fi MR }
\providecommand{\MRhref}[2]{%
  \href{http://www.ams.org/mathscinet-getitem?mr=#1}{#2}
}
\providecommand{\href}[2]{#2}

\section*{Author information}

\begingroup
\footnotesize
\renewcommand{\arraystretch}{1.03}
\noindent\begin{tabular*}{\linewidth}{@{\extracolsep{\fill}}lll@{}}
\authorinfo{0000-0002-0721-0735} & \authorinfo{0009-0009-0863-663X} & \authorinfo{0009-0001-0313-8406}\\
\noalign{\vskip .85em}
\authorinfo{0009-0008-7248-3976} & \authorinfo{0000-0001-7508-8754} & \authorinfo{0009-0002-3488-1291}
\end{tabular*}
\endgroup
\makeatletter
\let\enddoc@text\@empty
\makeatother

\newgeometry{hmargin=1.15in,vmargin=1.16in}
\pagestyle{plain}
\raggedbottom
\setlength{\parindent}{0pt}
\setlength{\parskip}{.45em}
\renewcommand{\arraystretch}{1.10}
\setcounter{section}{0}
\renewcommand{\sectionname}{}
\renewcommand{\thesection}{S\arabic{section}}
\renewcommand{\theHsection}{supp.\arabic{section}}
\pdfbookmark[0]{Supplementary material}{supplement}
\begin{center}
{\large\bfseries Supplementary material\par}
{\normalsize\itshape How to test the decision rules in other settings\par}
\end{center}
\small

\section{What can change a decision?}\label{app:transfer-evidence}
A request, a change of vote and a change of outcome are different events.
We first check the decision rule in the market simulations. The six tests
in Section~\ref{app:transfer-selection} are proposals for new data. None of the twelve settings
has been validated outside the simulators.

\subsection{Voting and requests}\label{app:transfer-trigger}
In configuration C, the request band defaults to 0.15 in the frozen model,
the margin correction alone, Composite I and the two extended market
models. Composite II defaults to zero (Table~\ref{tab:configs}).
A request requires an eligible voter, a hidden attribute and a round left.
The CEO resolves a remaining tie at the final decision.

\medskip
\begin{tabularx}{\linewidth}{@{}Xrrr@{}}
\toprule
Weights and implementation & Band 0 & Band 0.15 & Requests per tie\\
\midrule
Equal weights, all five routines & 0 & 20 & No tie possible\\
Role weights, distance test & 4 & 10 & 2 or 3\\
Role weights, direct bounds (Composite II) & 4 & 18 & 5\\
\bottomrule
\end{tabularx}

\smallskip
The first two numeric columns count eligible profiles out of 32 on
CPython 3.12.5, without frequency weights. The archived check fixed
the votes and allowed one round in each of five C routines, with two
weight schemes and two bands ($32\times5\times2\times2=640$ cases).
These checks concern decision logic. They do not estimate revenue effects.
The separate classification experiment uses no vote band.

With equal weights, two or three yes votes give 0.4 or 0.6. At a positive
band of 0.15 these profiles permit requests. Only the losing side may
revise, so it cannot reverse a strict majority. With role weights, the CEO
and either Finance or Sales reach 0.50. Those pairs and their complements
give four ties. All four triggered requests. Only yes voters could ask in
the distance-test routines. Either side could ask in Composite II.

In exact arithmetic, 18 role-weight profiles lie in the closed 0.15 band.
At its endpoints, rounding and summation order matter. Testing
$|S-0.5|\leq0.15$ admitted 10 profiles on CPython 3.12.5 and the same
arithmetic admitted 11 on 3.9.6. Direct bounds admitted 18 on 3.12.5.
The original Composite I runtime is unknown. The tolerance for settling
a final tie is a separate rule (Appendix~\ref{app:register}, DR7).

\section{Seven questions before applying a result}\label{app:transfer-conditions}
\begin{tabularx}{\linewidth}{@{}lX@{}}
\toprule
ID & Question for the proposed setting\\
\midrule
T1 & How much does a failed pursuit cost?\\
T2 & How often does demand exceed available capacity?\\
T3 & Do specialist scores predict the outcome of interest?\\
T4 & Which weighted vote profiles admit requests?\\
T5 & Who may change a vote at a tie or under a strict majority?\\
T6 & What accuracy and cost can full access achieve?\\
T7 & Does changing a rule have different effects under other settings?\\
\bottomrule
\end{tabularx}

\clearpage
\section{Six tests in twelve settings}\label{app:transfer-selection}
For each pair of settings, compare policies on matched cases using a common
outcome. Prespecify a minimum meaningful difference and an uncertainty
interval. An imprecise estimate cannot by itself rule out an effect.
The predictions below are conjectures. The simulations do not establish
a benefit from a chair's vote or from higher pursuit costs.

\par\medskip\textbf{Costly pursuit of opportunities.} \textit{Bid selection and investment screening (T1, T2, T3).}
If C incurs fewer failures, raising their unit cost should favour C over B.
Estimate the cost of preparing an unsuccessful bid or completing diligence
on a rejected investment. Replay the same opportunities under each policy,
holding the capacity budget fixed. Vary the sunk cost alone. A decline
in the profit difference between C and B as cost rises would contradict
the predicted widening of C's advantage. The twenty-attribute experiment
changes several rules together (\S\ref{sec:results-explorations}).

\par\medskip\textbf{Expert committees.} \textit{Expert panels and peer allocation of fixed quotas (T2, T4, T5).}
A chair with better information on tied cases might resolve them more
accurately than the panel. Record the initial votes and compare a chair's casting vote with one
additional discussion round on tied cases. Use an external measure of
decision quality under the same quota. If discussion corrects more errors
at the same cost, the predicted advantage of the chair fails.

\par\medskip\textbf{Conditional escalation.} \textit{Budgeted referrals and local decisions with a message limit (T4, T5).}
With only dissenters revising, the majority retains its initial votes.
Record each case before and after referral, including cases that never
reach a second tier. Vary the message budget while keeping initial
votes fixed. A reversal of a strict majority would contradict the
one-sided update rule in Section~\ref{app:transfer-trigger}. Count ties separately.

\par\medskip\textbf{Systematic second opinion.} \textit{Routine double review and review with unrestricted access (T3, T6).}
Extra facts might correct first-pass errors. Give every case a second review. Randomize access to previously hidden
facts while keeping the scoring rule and observation process fixed.
A comparable accuracy gain under restricted access would weaken an
explanation based on access alone. The simulated reviewer also changed
how scores were combined (\S\ref{sec:results-second-opinion}).

\par\medskip\textbf{Combining local decisions.} \textit{Binary panel votes and serial lot inspections (T3, T6).}
Pooling could retain distinctions lost in binary votes.
Estimate individual error rates on a training sample. On held-out cases,
compare weighted votes, pooled scores and weights based on those rates.
If an interval rules out a meaningful reduction in regret, the alternative
rule has no material advantage under that loss function.

\par\medskip\textbf{Dividing context among agents.} \textit{Specialized agents and alternative information partitions (T6, T7).}
As context grows, processing costs could erase the value of extra facts.
Vary context size and the allocation of facts across roles while keeping
the task and payoff fixed. Charge for acquiring and processing information.
A persistent lead for full access after these costs would rule out the
predicted crossover over the tested range.

\section{Limits of the comparison}
The market rules cannot represent two-sided reconsideration away from
ties. Learning across cases, correlated errors and procedural legitimacy
require separate tests or different objectives. A gain in classification
accuracy cannot be compared directly with a revenue difference.


\begin{thebibliography}{1}

\bibitem{hong2004groups}
Lu~Hong and Scott~E. Page, \emph{Groups of diverse problem solvers can
  outperform groups of high-ability problem solvers}, Proceedings of the
  National Academy of Sciences \textbf{101} (2004), no.~46, 16385--16389.

\bibitem{pynadath2002communicative}
David~V. Pynadath and Milind Tambe, \emph{The communicative multiagent team
  decision problem: Analyzing teamwork theories and models}, Journal of
  Artificial Intelligence Research \textbf{16} (2002), 389--423.

\bibitem{radner1962team}
Roy Radner, \emph{Team decision problems}, The Annals of Mathematical
  Statistics \textbf{33} (1962), no.~3, 857--881.

\bibitem{tsitsiklis1985complexity}
John~N. Tsitsiklis and Michael Athans, \emph{On the complexity of decentralized
  decision making and detection problems}, IEEE Transactions on Automatic
  Control \textbf{30} (1985), no.~5, 440--446.

\bibitem{yen2006cast}
John Yen, Xiaocong Fan, Shuang Sun, Timothy Hanratty, and John Dumer,
  \emph{Agents with shared mental models for enhancing team decision makings},
  Decision Support Systems \textbf{41} (2006), no.~3, 634--653.

\end{thebibliography}
\end{document}